%% file: acl_onegoal.tex
\pdfoutput=1
\documentclass[11pt]{article}
\PassOptionsToPackage{hyperfootnotes=false}{hyperref}
\usepackage[preprint]{acl}
\usepackage{latexml}
\iflatexml\else
\fi
\usepackage{times}
\usepackage{latexsym}
\usepackage[T1]{fontenc}
\usepackage[utf8]{inputenc}
\usepackage{microtype}
\usepackage{inconsolata}
\usepackage{graphicx}
\usepackage{amsmath,amssymb}
\usepackage{booktabs}
\usepackage{array}
\DeclareMathOperator{\clip}{clip}
\DeclareMathOperator{\logit}{logit}
\newcommand{\method}{\textsc{OneGoal}}
\title{OneGoal: Personalized Short Video Ad Creation Aligned with Business Goals}
\input{onegoal_authors}

\begin{document}
\raggedbottom
\maketitle
\begin{abstract}
Personalized short video advertising requires translating audience preferences and product information into compelling creative strategies. While recent advances have improved automated video production, effectively adapting marketing decisions to evolving audience preferences and optimizing creative strategies with business feedback remain challenging. We propose \method{}, a framework for personalized short video advertisement creation. First, we introduce a multimodal audience modeling approach that continuously captures evolving preferences for content, presentation, and expression from viewing behavior. Second, we develop a strategy learning framework that integrates overall business performance with fine grained feedback on creative expressions, enabling more effective and distinctive marketing strategies. Online experiments demonstrate that audience preference updating improves CTR, CVR, and CTCVR by 1.96\%, 0.99\%, and 2.97\%, respectively. We deployed \method{} in a production short-video advertising workflow and observed a 4.55\% relative lift in CTR.
\end{abstract}

\section{Introduction}
\input{onegoal_introduction}
\section{Related Work}
\input{onegoal_related_work}
\section{Method}
We study personalized short video advertising for an audience $\mathcal A$ with fixed membership within each evaluation episode. The system combines prior preferences with newly observed video evidence; Strategy Planning receives the updated Audience Profile $P_{\mathcal A}^{t}$, Product Facts $F$, Available Assets $A$, and Asset Constraints $C$, which include production limits. The business objective remains fixed to click engagement throughout the study. The system produces an updated audience profile, a structured advertising strategy, and a rendered video, with separate parameters $\psi$, $\theta$, and $\omega$ for profile updating, strategy generation, and fixed production.
\begin{figure*}[t]
 \centering
 \includegraphics[width=\textwidth]{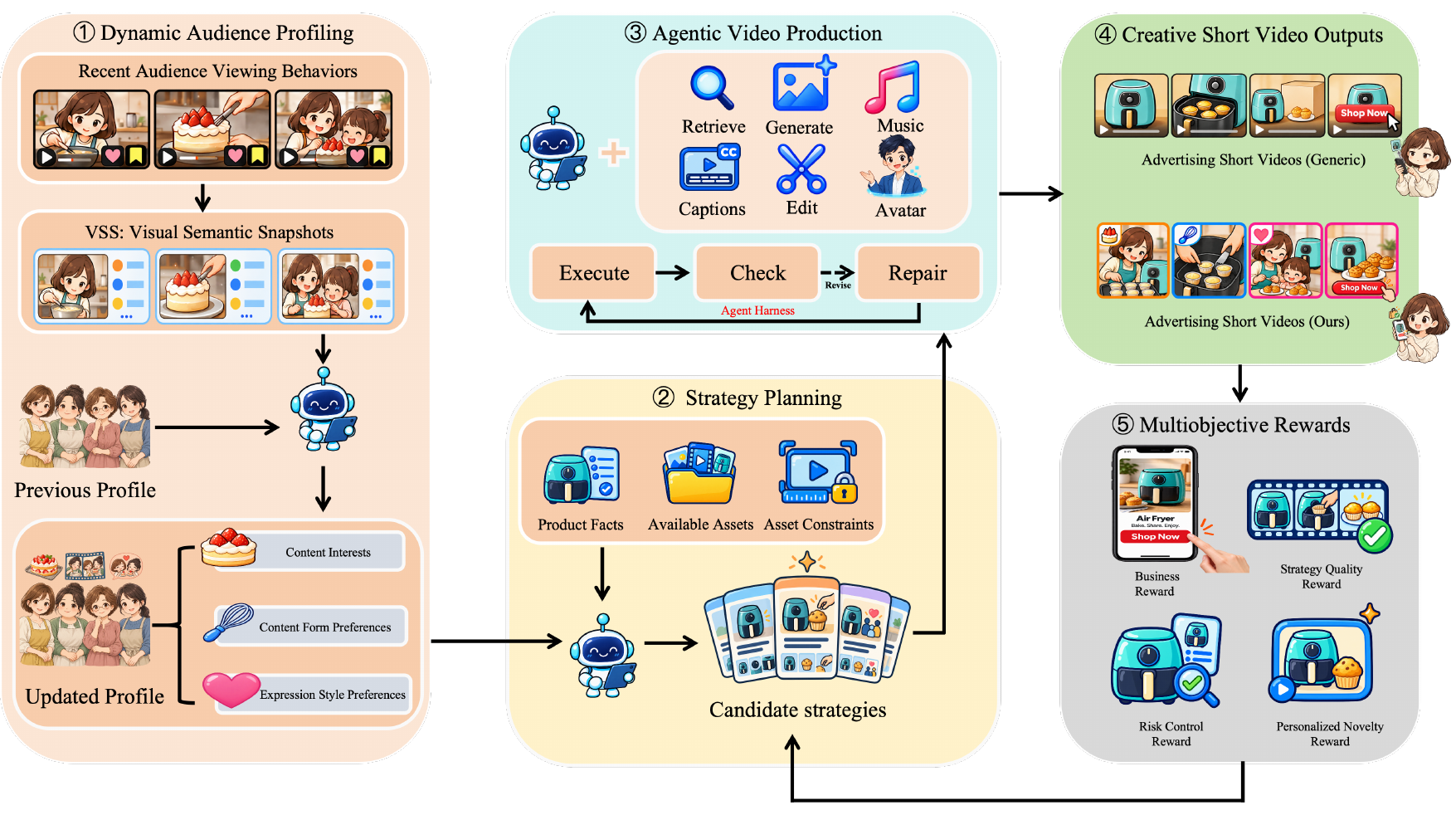}
 \caption{Overview of \method{}. Dynamic Audience Profiling produces an Updated Profile for Strategy Planning, which combines Product Facts, Available Assets, and Asset Constraints to produce Candidate Strategies. Agentic Video Production uses an Agent Harness to execute, check, and repair the videos. Multiobjective Rewards update the strategy generator.}
 \label{fig:onegoal-overview}
\end{figure*}
\input{onegoal_audience_profile}
\input{onegoal_strategy}
\section{Experiments}
\input{onegoal_experiments}

\section{Conclusion}
We presented \method{}, which transforms audience viewing evidence into structured short video advertising strategies. VSS and supervised profile updating capture preferences for content, presentation, and expression; Span Attribution combines complete strategy assessments with feedback on individual creative expressions. In online comparisons, profile updating improves CTR, CVR, and CTCVR by 1.96\%, 0.99\%, and 2.97\%, while the complete strategy policy improves CTR by 4.55\% over SFT. These results support the value of linking audience understanding with creative strategy learning while using a fixed production workflow.

\clearpage
\section*{Limitations}
Audience feedback reflects observed exposure and may retain selection bias. Automated quality assessments may miss subtle factual risks or misjudge novelty, and production randomness can introduce variation even when tools are fixed.

\bibliography{onegoal_references}
\clearpage
\appendix
% Appendix-only numbering: Figure A1, Tables B1/C1/D1.
\renewcommand{\thefigure}{\Alph{section}\arabic{figure}}
\renewcommand{\thetable}{\Alph{section}\arabic{table}}
\setcounter{figure}{0}
\setcounter{table}{0}
\input{onegoal_appendix_revised}
\end{document}

%% file: onegoal_authors.tex
\iflatexml
  \usepackage{authblk}
  \makeatletter
  \@ifundefined{ltx@authors@multiline}{}{%
    \let\ltx@authors@oneline\ltx@authors@multiline}
  \makeatother
  \author[sun]{Qingxuan Sun\textsuperscript{*}\thanks{These authors contributed equally.}}
  \author[zuo]{Chen Zuo\textsuperscript{*}\thanks{These authors contributed equally.}}
  \author[wang]{Zhongyu Wang\textsuperscript{*}\thanks{These authors contributed equally.}}
  \author[qiao]{Jiayang Qiao}
  \author[qian]{Qiuhao Qian\textsuperscript{\textdagger}\thanks{Corresponding author.}}
  \author[cui]{Songyan Cui}

  \affil[sun]{KuaiShou Inc.\\
    \href{mailto:sunqingxuan@kuaishou.com}{\texttt{sunqingxuan@kuaishou.com}}}
  \affil[zuo]{KuaiShou Inc.\\
    \href{mailto:zuochen05@kuaishou.com}{\texttt{zuochen05@kuaishou.com}}}
  \affil[wang]{KuaiShou Inc.; Beihang University\\
    \href{mailto:wangzhongyu@buaa.edu.cn}{\texttt{wangzhongyu@buaa.edu.cn}}}
  \affil[qiao]{KuaiShou Inc.\\
    \href{mailto:qiaojiayang@kuaishou.com}{\texttt{qiaojiayang@kuaishou.com}}}
  \affil[qian]{KuaiShou Inc.\\
    \href{mailto:qianqiuhao@kuaishou.com}{\texttt{qianqiuhao@kuaishou.com}}}
  \affil[cui]{KuaiShou Inc.\\
    \href{mailto:cuisongyan@kuaishou.com}{\texttt{cuisongyan@kuaishou.com}}}
\else
  \newcommand{\authormark}[1]{\textsuperscript{\normalfont#1}}
  \author{
    \normalfont
    \textbf{Qingxuan Sun}\authormark{1}\thanks{These authors contributed equally.}\quad
    \textbf{Chen Zuo}\authormark{1,*}\quad
    \textbf{Zhongyu Wang}\authormark{1,2,*}\\
    \textbf{Jiayang Qiao}\authormark{1}\quad
    \textbf{Qiuhao Qian}\authormark{1}\thanks{Corresponding author.}\quad
    \textbf{Songyan Cui}\authormark{1}\\[0.4em]
    \authormark{1}KuaiShou Inc.\qquad
    \authormark{2}Beihang University\\[0.3em]
    {\small\texttt{\{sunqingxuan,zuochen05,qiaojiayang\}@kuaishou.com}}\\
    {\small\texttt{\{qianqiuhao,cuisongyan\}@kuaishou.com}}\\
    {\small\texttt{wangzhongyu@buaa.edu.cn}}
  }
\fi

%% file: onegoal_introduction.tex
Short video advertising depends on choices that come before video generation: which product benefits to emphasize, what evidence to show, and how to organize the story for a particular audience. Generative production agents increasingly coordinate scripts, shots, and audiovisual editing \citep{videonarrator2024,mavis2026}. Yet the same product can call for different hooks, demonstrations, and narrative styles across audiences. Viewing behavior offers clues about these preferences, but raw watch histories are difficult to use directly when planning a new advertisement.

Existing language based user profiles summarize behavioral interests \citep{zhang2024gpg,chen2025hllm,zhu2024liber}. For video advertising, useful preference evidence also lies in the presentation and narrative of watched videos, not just their topics. A second challenge arises when learning from campaign outcomes: clicks and other outcomes summarize complete advertisements, whereas unsupported claims, weak arguments, and repetitive hooks can be traced to specific creative choices. Advertising text generation has begun to use measured performance for optimization \citep{jiang2025adllama,chen2025ctrtext}, motivating closer connections between strategy level feedback and individual expressions.

We introduce \method{}, which constructs Visual Semantic Snapshots (VSS) from representative video segments and updates an interpretable Audience Profile through supervised learning and aggregated viewing feedback. The Video Strategy Generator uses this profile together with Product Facts, Available Assets, and Asset Constraints to create Candidate Strategies that specify selling points, narrative organization, and storyboards. A fixed Video Production Agent executes the strategies. Four complementary rewards assess business performance, strategy quality, risk control, and personalized novelty. Span Attribution uses localized assessments to refine creative decisions alongside global strategy feedback.

The contributions are twofold. First, VSS and supervised profile updating connect multimodal viewing evidence to recurring changes in creative preferences. Second, we develop Span Attribution to optimize a single strategy model by combining business outcomes with global strategy assessments and feedback on specific creative expressions.

%% file: onegoal_related_work.tex
\subsection{Audience Preference Modeling and Personalized Generation}
Language based profiles summarize behavioral histories into explicit preferences and can be optimized for recommendation \citep{zhang2024gpg,gao2024langptune}. PersonaX extracts multiple personas from long sequences, while SPECTRA estimates preference distributions to recover less frequent interests \citep{shi2025personax,zhang2025spectra}. Related work studies profile changes over successive interactions and infers interests from longitudinal multimodal evidence \citep{jiang2025personamem,zhang2026socialpersona}. In short video recommendation, segment representations and multimodal behavior sequences capture temporal viewing interests \citep{he2025segmm,zhao2025mmshortvideo}. These methods primarily evaluate preference prediction, recommendation, or personalized responses.

Personalized advertising extends behavioral modeling to generation. HLLM-Creator uses hierarchical interests, user clustering, and candidate pruning for advertising titles, whereas Uni-AdGen combines multimodal history understanding with joint image and text generation \citep{chen2025hllm,xu2026uniadgen}. An open challenge is to represent both content interests and preferences for video presentation, narrative, and expression, while retaining interpretable evidence of changes across an audience.

\subsection{Agentic Video and Advertising Creation}
Video creation methods use multimodal understanding to produce scripts and edits from raw footage, or exploit narrative cues to select and arrange video segments \citep{qian2025vcllm,hive2025}. Multiagent frameworks coordinate script writing, shot planning, visual synthesis, and audio generation \citep{mavis2026,xu2025mmstoryagent}. Advertising specific methods incorporate creative knowledge linking selling points to visual and motion content, or analyze the narrative functions of scenes \citep{liu2026kdcvg,yang2026vadstory,gao2026creativeads}.

NextAds studies generation and integration of personalized creatives beyond fixed inventories. RaG connects recommendation preferences to video production through semantic identifiers and video generation agents \citep{xu2026nextads,cheng2026rag}. AgenticGen trains strategy selection and draft generation using supervised learning, preference optimization, and reinforcement learning informed by advertising outcomes \citep{bu2026agenticgen}. Although these methods advance personalization and production planning, learning explicit marketing decisions about selling points, supporting evidence, and narrative organization remains difficult to separate from changes in the video production process.

\subsection{Advertising Optimization with Business Feedback}
AdLlama learns advertising text generation through reinforcement learning with historical performance, while online preference optimization derives confidence weighted comparisons from click feedback \citep{jiang2025adllama,chen2025ctrtext}. RELATE combines performance and compliance objectives in advertising text policy learning \citep{wang2026relate}. These methods establish the value of measured business outcomes, primarily for text generation.

GenCO assigns combination level advertising feedback to constituent creative elements using multi instance reward learning \citep{gu2025genco}. Research on language model optimization also redistributes holistic rewards to tokens or learns feedback for segments and individual tokens \citep{li2025red,yin2025segreward,chen2025qrm}. Such approaches reduce sparse supervision, but delayed advertisement outcomes do not directly indicate which claims, arguments, or creative expressions require revision. Integrating business feedback with explicit assessments of marketing logic, risk, and novelty at appropriate spans remains challenging.

%% file: onegoal_audience_profile.tex
\subsection{Dynamic Audience Profiling}
\label{sec:profile}
\begin{figure*}[t]
\centering
\includegraphics[width=0.95\textwidth,height=0.36\textheight,keepaspectratio]{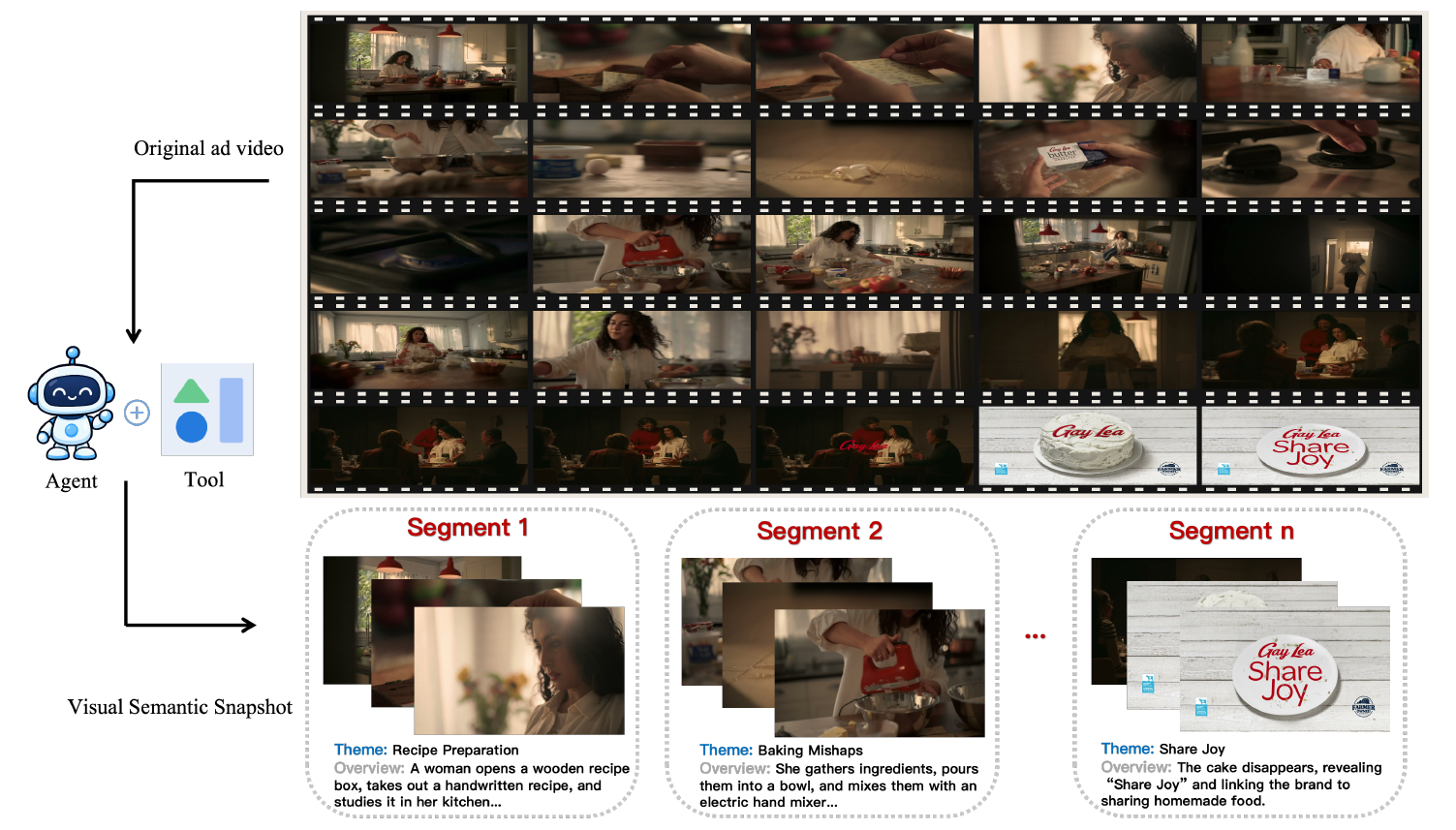}
\caption{Visual Semantic Snapshot (VSS) construction. An Agent and Tool segment an Original Ad Video and pair representative frames with the segment \emph{Theme} and \emph{Overview}. Multiple snapshots retain distinct visual evidence from the observed video.}
\label{fig:vss-construction}
\end{figure*}

\paragraph{Visual Semantic Snapshots.}
We construct Visual Semantic Snapshots (VSS) from videos with an observed watch ratio of at least 0.8. As shown in Figure~\ref{fig:vss-construction}, an Agent and Tool segment the observed video into narrative units and retain representative frames together with each segment's \emph{Theme} and \emph{Overview}. Each snapshot keeps its video identifier and observation cutoff; no unseen footage is inferred. An update includes at most ten distinct videos and twelve snapshots per video. Sampling balances content and presentation diversity, removes near duplicates, and caps contributions from highly active viewers. Unlike a topic label, the resulting evidence retains visual form and narrative expression \citep{kong2025tuna,zhang2025sophia}.

\paragraph{Audience feedback.}
For preference $I$ and window $t$, let $N_t$ be active audience members, $n^+_{I,t}$ members with a positive viewing event, and $n^{\mathrm{exp}}_{I,t}$ exposed members. Define
\begin{equation}
 c_{I,t}=\frac{n^+_{I,t}}{N_t},\qquad
 a^{\mathrm{any}}_{I,t}=\frac{n^+_{I,t}}{n^{\mathrm{exp}}_{I,t}}.
 \label{eq:audience-support}
\end{equation}
Coverage $c$ measures positive reach; observed acceptance $a^{\mathrm{any}}$ measures positive response among exposed members. We also summarize positive viewing responses $h_{u,I,t,s,j}$ within supported viewing strata $s$:
\begin{equation}
\begin{aligned}
\bar h_{u,I,t,s}
&=\frac{\sum_{j=1}^{e_{u,I,t,s}}h_{u,I,t,s,j}}{e_{u,I,t,s}},\\
\widehat r_{I,t}^{\mathrm{std}}
&=\sum_{s\in\mathcal S^{\mathrm{cmp}}}\alpha_s
\frac{\sum_{u\in\mathcal U_{I,t,s}}\bar h_{u,I,t,s}}
{|\mathcal U_{I,t,s}|}.
\end{aligned}
\label{eq:standardized-response}
\end{equation}
Here $e_{u,I,t,s}$ counts valid exposures and $\alpha_s$ are shared nonnegative reference weights. The standardized response accompanies VSS and the population summaries in profile updating.

\paragraph{Recursive profile updating.}
The Updated Profile retains \emph{Content Interests}, \emph{Content Form Preferences}, and \emph{Expression Style Preferences}, each linked to supporting evidence. The updater combines the previous profile with new multimodal evidence:
\begin{equation}
 P_{\mathcal A}^{t}=f_{\psi}\!\left(P_{\mathcal A}^{t-1},\mathcal E_{\mathcal A}^{t}\right),
 \label{eq:audience-update}
\end{equation}
where $\mathcal E_{\mathcal A}^{t}$ contains VSS, narrative descriptions, and audience feedback. The updater retains, refines, adds, or weakens preferences according to supported evidence. Profile membership is fixed within an episode; its initial state comes from historical observations.

\begin{figure*}[t]
\centering
\includegraphics[width=0.95\textwidth,height=0.41\textheight,keepaspectratio]{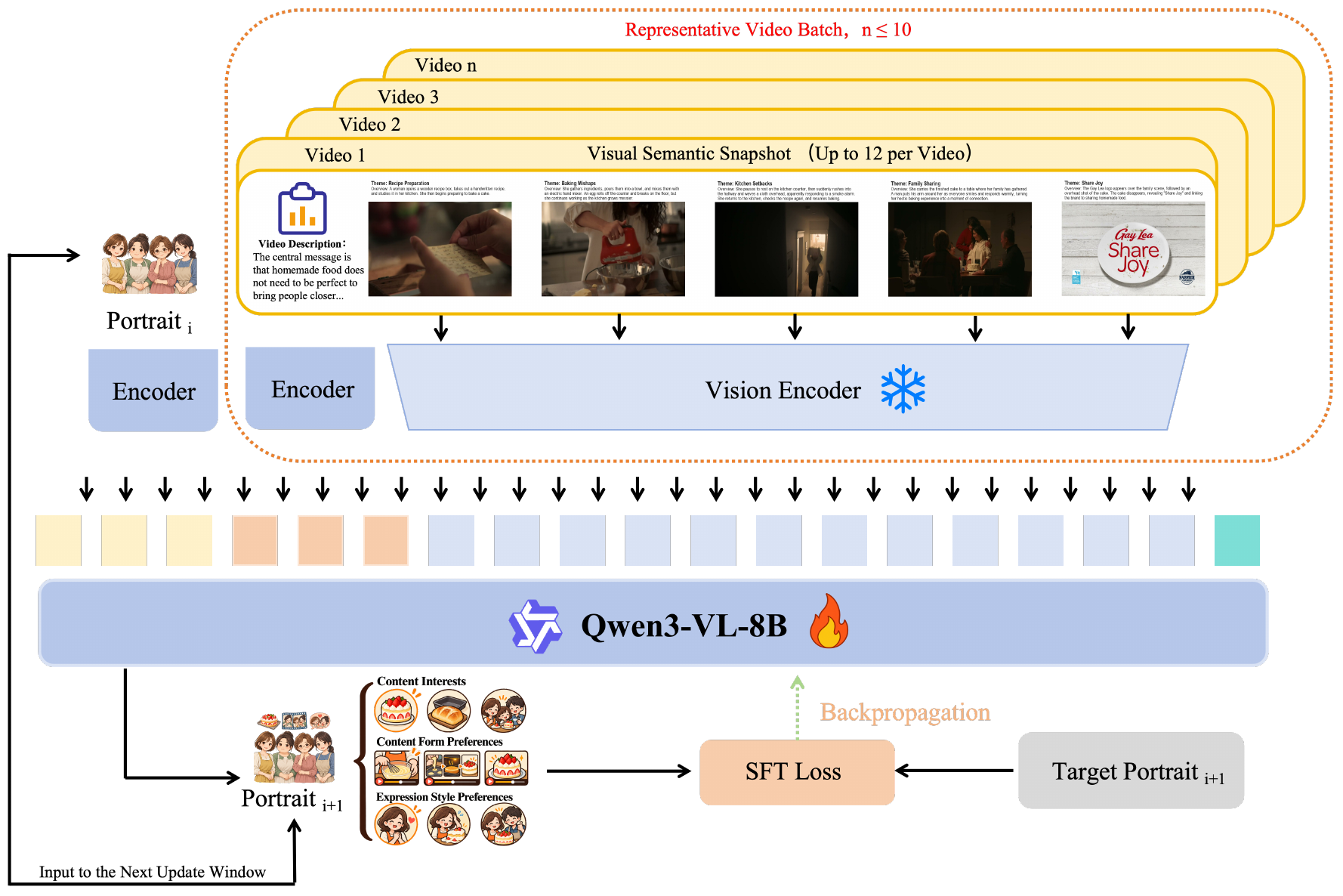}
\caption{Supervised Audience Profile updating. Representative videos provide VSS; the frozen Vision Encoder supplies visual tokens, and Qwen3-VL-8B learns to produce the target profile through SFT Loss.}
\label{fig:profile-update}
\end{figure*}

\paragraph{Supervised profile updating.}
Figure~\ref{fig:profile-update} shows the complete profile training path. Qwen3-VL-8B \citep{bai2025qwen3vl,bai2025qwen25vl} receives the previous Portrait, VSS, and accompanying audience feedback; its Vision Encoder is frozen. Claude Opus 4.8 supplies target profiles from the same evidence available before the cutoff. Writing the target as $z=P_{\mathcal A}^{t,*}$, the profile SFT objective is
\begin{equation}
\mathcal L_{\mathrm{SFT}}^{\mathrm{prof}}
=-\mathbb E\!\sum_{\ell=1}^{|z|}
\log p_{\psi}\!\left(z_\ell\mid z_{<\ell},
P_{\mathcal A}^{t-1},\mathcal E_{\mathcal A}^{t}\right).
\label{eq:audience-sft}
\end{equation}
Only target profile tokens contribute to the loss. At inference, the predicted Portrait $i{+}1$ becomes the next update's Portrait $i$. The profile updater is trained separately from the Video Strategy Generator and remains frozen during strategy optimization. 

%% file: onegoal_strategy.tex
\subsection{Creative Strategy Learning}
\label{sec:strategy}

\paragraph{Strategy Planning and production.}
In the Strategy Planning stage of Figure~\ref{fig:onegoal-overview}, the Video Strategy Generator receives the Updated Profile $P_{\mathcal A}^{t}$, Product Facts $F$, Available Assets $A$, and Asset Constraints $C$. It samples $G$ Candidate Strategies:
\begin{equation}
 \begin{aligned}
 x&=(P_{\mathcal A}^{t},F,A,C),\\
 y_i&\sim\pi_{\theta_{\mathrm{old}}}(\cdot\mid x),\\
 V_i&=\mathcal F_{\mathrm{prod}}(y_i,A,C;\omega).
 \end{aligned}
 \label{eq:strategy-rollout}
\end{equation}
Here $F$ supplies verified claims, $A$ supplies permitted multimodal assets, and $C$ bounds their use and production actions. The strategy specifies a creative angle, core message, hook, selling points, marketing logic, narrative, storyboard, and CTA.

In Agentic Video Production, the Video Production Agent uses a fixed Agent Harness for asset retrieval, generation, editing, checking, and local repair. 

\input{onegoal_strategy_sft}

\subsubsection{Four Complementary Rewards}
\label{sec:rewards}
\begin{figure*}[t]
 \centering
 \includegraphics[width=0.96\textwidth]{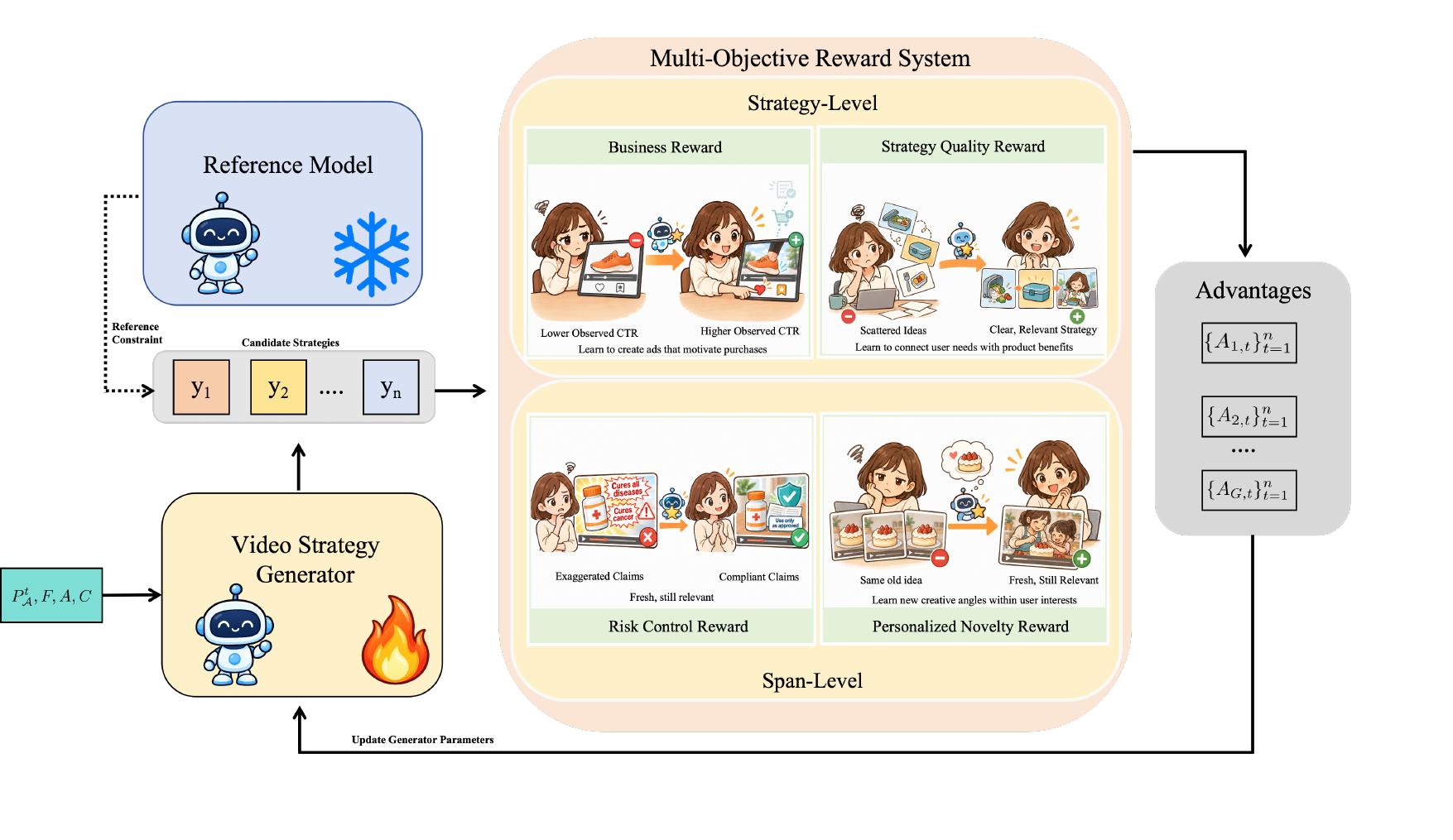}
 \caption{Multiobjective Reward System for the Video Strategy Generator. The Business Reward and Strategy Quality Reward assess complete strategies at strategy level; the Risk Control Reward and Personalized Novelty Reward annotate expressions at span level. The resulting advantages update the generator, while the Reference Model and video production tools remain frozen.}
 \label{fig:reward-overview}
\end{figure*}

The Business Reward and Strategy Quality Reward assess complete creative plans, whereas the Risk Control Reward and Personalized Novelty Reward annotate specific expressions (Figure~\ref{fig:reward-overview}). A fixed evaluator judges strategy content without access to future delivery outcomes; only the business branch reads observed serving logs.

\paragraph{Business Reward.}
Let $c_i$ and $n_i$ be valid clicks and impressions. With independent historical prior $p_0\in(0,1)$ and strength $\kappa>0$,
\begin{equation}
 \begin{aligned}
 \hat p_i&=\frac{c_i+\kappa p_0}{n_i+\kappa},\\
 \hat p_{\mathrm{base}}
 &=\frac{\sum_{j=1}^{G}c_j+\kappa p_0}
 {\sum_{j=1}^{G}n_j+\kappa}.
 \end{aligned}
 \label{eq:smoothed-ctr}
\end{equation}
The bounded relative reward is
\begin{equation}
 \begin{aligned}
 \Delta_i&=\logit(\hat p_i)-\logit(\hat p_{\mathrm{base}}),\\
 r_i^{\mathrm{bus}}&=\clip\!\left(\frac{\Delta_i}{\tau_b},-1,1\right).
 \end{aligned}
 \label{eq:business-reward}
\end{equation}
Here $\tau_b>0$ controls sensitivity. Only candidates with observed delivery feedback can form a complete rollout group; no separate business reward model is fitted.

\paragraph{Strategy Quality Reward.}
Four rubric criteria in $\{0,\tfrac12,1\}$ assess audience and product fit ($m_{i,1}$), coherent marketing and CTA ($m_{i,2}$), factual support ($e_{i,1}$), and feasible assets ($e_{i,2}$). Define
\begin{equation}
\begin{gathered}
q_i=\frac{m_{i,1}+m_{i,2}+e_{i,1}+e_{i,2}}{4},\\[-1pt]
r_i^{\mathrm{quality}}=0.9q_i+0.1b_i.
\end{gathered}
\label{eq:strategy-quality}
\end{equation}
Here $b_i=1$ when the first three criteria equal 1 and the fourth is at least $\tfrac12$; otherwise $b_i=0$.

\paragraph{Risk Control Reward.}
An independent judge identifies unsupported claims, factual conflicts, and compliance violations. Each event $e$ has severity $d_{i,e}\in[0,1]$, type weight $a_e\in[0,1]$, and a token span $S_{i,e}$. We distribute its penalty across the aligned tokens:
\begin{equation}
\begin{aligned}
b_{i,t}&=\sum_{e\in\mathcal E_i^r}
\frac{a_ed_{i,e}}{|S_{i,e}|}\mathbf1\{t\in S_{i,e}\},\\
r_{i,t}^{\mathrm{risk}}&=-\frac{b_{i,t}}{\tau_r+\sum_{k=1}^{T_i}b_{i,k}}.
\end{aligned}
\label{eq:risk-reward}
\end{equation}
Here $\tau_r>0$ bounds the total penalty while preserving sensitivity to severity. Mandatory compliance checks reject unsafe outputs before serving.

\paragraph{Personalized Novelty Reward.}
Novelty evaluates whether hooks, demonstrations, and narratives introduce fresh treatments relevant to audience preferences and earlier advertisements \citep{hou2025adcreativity}. For each annotated event, $\nu_{i,e}\in[-1,1]$ measures relevance and freshness, and $\gamma_{i,e}\in[0,1]$ represents evidence confidence:
\begin{equation}
\begin{aligned}
\widetilde r_{i,t}^{\mathrm{nov}}
&=\sum_{e\in\mathcal E_i^n}
\frac{\gamma_{i,e}\nu_{i,e}}{|S_{i,e}|}\mathbf1\{t\in S_{i,e}\},\\
r_{i,t}^{\mathrm{nov}}
&=\frac{\widetilde r_{i,t}^{\mathrm{nov}}}
{\max(1,\sum_{k=1}^{T_i}|\widetilde r_{i,k}^{\mathrm{nov}}|)}.
\end{aligned}
\label{eq:novelty-reward}
\end{equation}
The normalization bounds the local reward budget without penalizing necessary repetition of product facts.

\subsubsection{Joint Utility and Span Attribution}
The reward branches share bounded budgets. We normalize nonnegative weights within each branch so that $w_b+w_q=1$ and $w_r+w_n=1$. Define
\begin{equation}
 \begin{aligned}
 R_i&=w_b r_i^{\mathrm{bus}}
       +w_q(2r_i^{\mathrm{quality}}-1),\\
 r_{i,t}^{\mathrm{loc}}&=w_r r_{i,t}^{\mathrm{risk}}
                         +w_n r_{i,t}^{\mathrm{nov}},\\
 Q_{i,t}&=\sum_{k=t}^{T_i}r_{i,k}^{\mathrm{loc}},\qquad
 U_i=R_i+\lambda Q_{i,1}.
 \end{aligned}
 \label{eq:unified-return}
\end{equation}
Here $\lambda\geq0$ sets the local budget relative to the global score. Since $R_i\in[-1,1]$ and $\sum_t|r_{i,t}^{\mathrm{loc}}|\leq1$, the complete utility satisfies $U_i\in[-1-\lambda,1+\lambda]$. These bounds preserve the balance between business performance and creative quality, and between global and localized feedback.

We compute $\mu_U=G^{-1}\sum_jU_j$, $\sigma_U^2=G^{-1}\sum_j(U_j-\mu_U)^2$, and $s_U=\max(\sigma_U,s_{\min})$ with $s_{\min}>0$. The assigned advantage is
\begin{equation}
 A_{i,t}^{\mathrm{span}}
 =\frac{R_i+\lambda Q_{i,t}-\mu_U}{s_U}.
 \label{eq:unified-advantage}
\end{equation}
Both feedback branches share the same baseline and normalization scale; weights are fixed after validation.

Span annotations are obtained from completed strategies and allocate feedback to the expressions they evaluate (Section~\ref{sec:reward-experiments}).

Prior work studies segment and token feedback \citep{yin2025segreward,li2025red,chen2025qrm,cui2025prime}. We use the clipped GRPO objective \citep{shao2024deepseekmath,deepseek2025r1,yu2025dapo}. For the importance ratio and clipped surrogate, let $\bar\rho_{i,t}=\clip(\rho_{i,t},1-\epsilon,1+\epsilon)$:
\begin{subequations}\label{eq:policy-objective}
\begin{equation}
\rho_{i,t}(\theta)
=\frac{\pi_\theta(y_{i,t}\mid h_{i,t})}
       {\pi_{\theta_{\mathrm{old}}}(y_{i,t}\mid h_{i,t})},
\label{eq:policy-ratio}
\end{equation}
\begin{equation}
\ell_{i,t}
=\min\!\left\{\rho_{i,t}A_{i,t}^{\mathrm{span}},
\bar\rho_{i,t}A_{i,t}^{\mathrm{span}}\right\},
\label{eq:policy-clipped}
\end{equation}
\begin{equation}
\mathcal L_{\mathrm{policy}}
=-\mathbb E\!\left[\frac1G\sum_{i=1}^{G}\bar\ell_i\right]
+\beta\mathcal L_{\mathrm{KL}},
\label{eq:policy-loss}
\end{equation}
\end{subequations}
where $h_{i,t}=(x,y_{i,<t})$ and $\bar\ell_i=T_i^{-1}\sum_{t=1}^{T_i}\ell_{i,t}$. 
The KL term compares the strategy policy with a frozen SFT reference at sampled prefixes. Only output strategy tokens receive this loss. The profile updater, judges, production agent, and tool parameters remain fixed.

\paragraph{Business feedback collection.}
Eligible candidates receive the same exposure window and creative assignment protocol; fresh batches are collected between training rounds. The complete schedule and safeguards against creative level reranking are detailed in Appendix~\ref{app:configuration}.

%% file: onegoal_strategy_sft.tex
\subsubsection{Strategy Supervised Fine Tuning}
\label{sec:strategy-sft}
We initialize the Qwen3-VL-8B strategy policy by SFT on 100K validated context and strategy pairs generated by Claude Opus 4.8. Each context $x$ follows the four Strategy Planning inputs: Updated Profile, Product Facts, Available Assets, and Asset Constraints. The task objective is held fixed across the training set and is not an additional input field. Targets $y^*$ specify creative angles, hooks, selling points, marketing logic, narratives, storyboards, and CTAs. Three complementary supervision categories are summarized in Table~\ref{tab:strategy-sft-data}.

\begin{table}[t]
 \centering\small
 \caption{Composition of the 100K strategy SFT pairs. Counts refer to accepted context and strategy pairs, rather than unique products or requests.}
 \label{tab:strategy-sft-data}
 \setlength{\tabcolsep}{3pt}
 \begin{tabular}{@{}>{\raggedright\arraybackslash}p{0.34\linewidth}r >{\raggedright\arraybackslash}p{0.46\linewidth}@{}}
 \toprule
 Category & Count & Purpose\\
 \midrule
 Product and audience & 60K & General creative planning\\
 Audience contrast & 25K & Adaptation to audience preferences\\
 Constraint hard cases & 15K & Factual grounding and feasibility\\
 \midrule
 Total & 100K & Validated supervision\\
 \bottomrule
 \end{tabular}
\end{table}

Matched audience contrast samples vary preferences while holding products and assets fixed; hard cases introduce incomplete facts, limited materials, or restrictive constraints. Candidate strategies undergo schema, fact, and asset checks, independent Claude review calibrated by human examples, and downstream feasibility checks.

The student minimizes the autoregressive strategy token loss
\begin{equation}
\mathcal L_{\mathrm{SFT}}^{\mathrm{strat}}
=-\mathbb E_{(x,y^*)\sim\mathcal D_{\mathrm{SFT}}}
\sum_{\ell=1}^{|y^*|}
\log\pi_\theta(y_\ell^*\mid x,y_{<\ell}^*).
\label{eq:strategy-sft-loss}
\end{equation}
Context tokens are masked.

%% file: onegoal_experiments.tex
\label{sec:experiments}
We evaluate the quality of audience profiles, their influence on creative performance, and the contribution of Span Attribution under matched reward information.

\subsection{Experimental Setup}
\paragraph{Implementation.}
Qwen3-VL-8B implements both the profile updater and strategy policy with separately trained parameters. The strategy policy receives SFT on the 100K validated Claude Opus 4.8 examples described in Section~\ref{sec:strategy-sft}. Global Broadcast and Span Attribution share this SFT initialization, reward components, and matched training budgets. The production workflow, tool versions, available assets, and execution limits remain fixed across strategy comparisons. Appendix~\ref{app:configuration} lists configuration and reporting details.

\paragraph{Evaluation protocol.}
Profiles are built before each evaluation cutoff and tested on future viewing outcomes. User partitions are disjoint, audience membership is fixed per episode, and profile variants share candidate pools, labels, and a frozen evaluator. Final online traffic is separate from reinforcement learning data. CTR equals valid clicks divided by valid impressions. Blinded independent raters provide five point quality and novelty scores; Risk Rate uses original strategies before delivery filtering. Creative assignment is randomized at the user level after common product and placement ranking, without creative reranking. Appendix~\ref{app:configuration} summarizes training and online experiment configuration.

\subsection{Dynamic Audience Profiling Evaluation}
\label{sec:profile-experiments}
We compare three configurations. \emph{Without Dynamic Updating} freezes the initial historical profile. \emph{Dynamic w/o VSS} recursively updates it using video descriptions and audience feedback statistics without representative frames. \emph{With Dynamic Updating} uses the previous profile, VSS, descriptions, and feedback statistics. The dynamic variants differ only in access to visual evidence; both retain population statistics.

\paragraph{Profile matching evaluator.}
A frozen Qwen3-VL-Embedding-2B encoder represents the audience profile and video as $\mathbf p$ and $\mathbf v$. A Shared MLP maps each pair to a matching score:
\begin{equation}
\begin{aligned}
\mathbf x_{P,v}&=[\mathbf p;\mathbf v;|\mathbf p-\mathbf v|],\\
z_\phi(P,v)&=\operatorname{MLP}_\phi(\mathbf x_{P,v}).
\end{aligned}
\label{eq:audience-score}
\end{equation}
For preferred and less preferred videos with scores $z^+$ and $z^-$, the MLP is trained using
\begin{equation}
\mathcal L_{\mathrm{BPR}}=-\mathbb E\log\sigma(z^+-z^-).
\label{eq:audience-bpr}
\end{equation}
The trained evaluator remains fixed for all three profile configurations. Further pair construction details appear in Appendix~\ref{app:profile-evaluator}.

\begin{table}[t]
 \centering\small
 \caption{Future viewing prediction. Static denotes Without Dynamic Updating; Full dynamic denotes With Dynamic Updating. Higher is better for all three metrics.}
 \label{tab:profile-performance}
 \setlength{\tabcolsep}{2pt}
 \begin{tabular}{@{}lccc@{}}
 \toprule
 Profile & UAUC $\uparrow$ & NDCG@10 $\uparrow$ & Recall@2000 $\uparrow$\\
 \midrule
 Static & 0.6520 & 0.5400 & 0.3900\\
 Dynamic w/o VSS & 0.6621 & 0.5700 & 0.4120\\
 Full dynamic & \textbf{0.6674} & \textbf{0.5928} & \textbf{0.4323}\\
 \bottomrule
 \end{tabular}
\end{table}

\paragraph{Metrics and results.}
UAUC, NDCG@10, and Recall@2000 evaluate future observed viewing behavior using matched candidate pools and labels, without treating unexposed videos as negatives. Table~\ref{tab:profile-performance} shows that both updating variants outperform a frozen historical profile. Full VSS support additionally improves UAUC by 0.0053 over Dynamic w/o VSS, supporting the contribution of explicit visual evidence beyond descriptions and audience statistics. 

\subsection{Overall Advertising Performance}
\label{sec:audience-adaptation}
Two controlled evaluations separate audience evidence updating from policy optimization. Panel A of Table~\ref{tab:overall-performance} holds the SFT policy, product facts, assets, and production workflow fixed while changing whether profiles update. Panel B compares Dynamic + SFT, Dynamic + Global RL, and \method{}. All three use dynamic profiles and matched creative production resources; the two RL policies share initialization and optimization budgets.

\begin{table}[t]
 \centering\small
 \caption{Observed advertising CTR. Panel A evaluates profile updating; Panel B compares strategy optimization methods.}
 \label{tab:overall-performance}
 \begin{tabular}{@{}lcc@{}}
 \toprule
 Configuration & CTR $\uparrow$ & Relative lift $\uparrow$\\
 \midrule
 \multicolumn{3}{@{}l}{\textit{A: Dynamic audience profiling}}\\
 Without dynamic updating & 3.125\% & Baseline\\
 With dynamic updating & \textbf{3.186\%} & \textbf{+1.96\%}\\
 \midrule
 \multicolumn{3}{@{}l}{\textit{B: Independent online A/B/n evaluation}}\\
 Dynamic + SFT & 3.186\% & Baseline\\
 Dynamic + Global RL & 3.275\% & +2.80\%\\
 \method{} & \textbf{3.331\%} & \textbf{+4.55\%}\\
 \bottomrule
 \end{tabular}
\end{table}

\paragraph{Online results.}
Panel A isolates audience updating under a fixed SFT policy and records relative gains of 0.99\% in CVR and 2.97\% in CTCVR. Panel B compares three policies sharing the same production conditions and audience profiles. Following common eligibility and ranking, a separate experimental layer assigns creative variants without additional reranking; user assignments remain fixed. Table~\ref{tab:overall-performance} shows gains from policy optimization and a further improvement from Span Attribution. Reported results apply to eligible randomized traffic.

\subsection{Effectiveness of Span Attribution}
\label{sec:reward-experiments}
Both conditions retain the Business Reward, Strategy Quality Reward, Risk Control Reward, and Personalized Novelty Reward. Global Broadcast assigns every token
\begin{equation}
 A_{i,t}^{\mathrm{global}}=\frac{U_i-\mu_U}{s_U},
 \qquad 1\leq t\leq T_i,
 \label{eq:sequence-ablation}
\end{equation}
whereas Span Attribution uses Eq.~\ref{eq:unified-advantage}. Reward ingredients, annotations, weights, utility, SFT initialization, reference model, and production and optimization budgets are matched. Only advantage assignment differs. Both rules are compared on identical scored rollouts; separately trained policies are then evaluated online. Their later rollout distributions may differ as optimization proceeds.

\begin{table}[t]
 \centering\small
 \caption{Effectiveness of Span Attribution on CTR, strategy quality, risk rate, and personalized novelty.}
 \label{tab:reward-ablation}
 \setlength{\tabcolsep}{3pt}
 \begin{tabular}{@{}lcccc@{}}
 \toprule
 Attribution & CTR $\uparrow$ & Quality $\uparrow$ & Risk $\downarrow$ & Novelty $\uparrow$\\
 \midrule
 Global Broadcast & 3.275\% & 3.62 & 8.3\% & 3.41\\
 Span Attribution & \textbf{3.331\%} & \textbf{3.70} & \textbf{6.7\%} & \textbf{3.68}\\
 \bottomrule
 \end{tabular}
\end{table}

Table~\ref{tab:reward-ablation} shows that Span Attribution improves click engagement, quality, and novelty while reducing the rate of risky strategies.

%% file: onegoal_appendix_revised.tex
\section{Audience Profile Evaluator}
\label{app:profile-evaluator}
\begin{figure*}[t]
 \centering
 \includegraphics[width=0.89\textwidth]{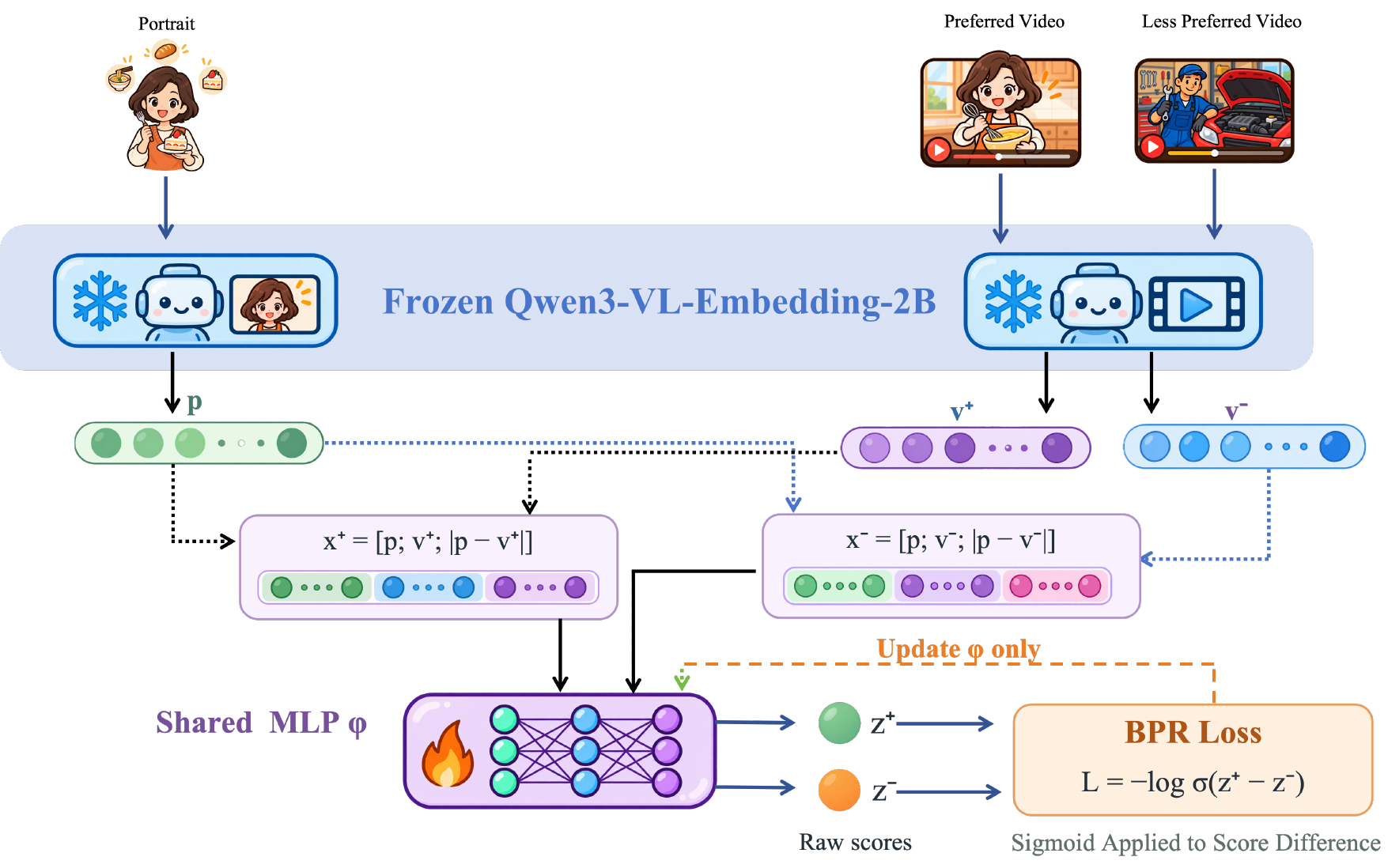}
 \caption{Independent audience profile and video matching evaluator. A frozen Qwen3-VL-Embedding-2B encoder represents the audience profile and candidate videos; a shared MLP is optimized with BPR loss.}
 \label{fig:profile-evaluator}
\end{figure*}

We build an independent profile-to-video matching evaluator to measure how well audience profiles represent preferences for future video content (Figure~\ref{fig:profile-evaluator}). A frozen Qwen3-VL-Embedding-2B encodes the audience profile and candidate video, and a shared MLP predicts their matching score. Only the MLP is trained, using BPR loss to learn relative video preferences.

\paragraph{Preference pairs.}
For each audience and profile observation window, preferred and less preferred videos are determined from subsequent viewing behavior. Pairs compare videos under comparable exposure conditions, with preference strength determined by valid watch ratios. To reduce the influence of repeated exposure, viewing feedback is first aggregated per member within the corresponding conditions.

\paragraph{Evaluation.}
Static profiles, dynamic profiles without VSS, and full dynamic profiles use the same representation schema and matching evaluator. Evaluator training and final testing are separated by audience and observation window. All profile variants share the same candidate video sets and are evaluated using UAUC, NDCG@10, and Recall@2000.

\section{Training and Experimental Configuration}
\label{app:configuration}
\subsection{Model Training}
Both the audience profile updater and the Video Strategy Generator use Qwen3-VL-8B and are trained on eight H200 GPUs. The profile updater freezes its vision encoder and is optimized by supervised learning. The strategy generator is first supervised fine-tuned and subsequently optimized with GRPO. Global Broadcast and Span Attribution start from the same strategy SFT checkpoint, with identical training data, reward components, and optimization budgets.

\setcounter{table}{0}
\begin{table}[t]
\centering\footnotesize
\caption{Training hyperparameters for the audience profile updater and the strategy generator.}
\label{tab:appendix-training}
\setlength{\tabcolsep}{3pt}
\begin{tabular}{@{}p{0.24\columnwidth}p{0.19\columnwidth}p{0.49\columnwidth}@{}}
\toprule
Setting & Profile model & Strategy model\\
\midrule
Learning rate & $2.0\times10^{-5}$ & SFT: $3.0\times10^{-5}$; GRPO: $8.0\times10^{-7}$\\
Epochs & 3 & SFT: 2; GRPO: 3\\
Batch size & 256 & 64\\
Group size & -- & GRPO: 8\\
Clip / KL & -- & $0.2$ / $0.05$\\
Global & -- & $(w_b,w_q)\approx(0.8,0.2)$\\
Local & -- & $(w_r,w_n)\approx(0.7,0.3)$\\
Span scale & -- & $\lambda\approx0.6$\\
\bottomrule
\end{tabular}
\end{table}

\subsection{Online Experiment Configuration}
Two online evaluations separately measure audience profile updating and strategy optimization. The profile comparison uses static and updated profiles with the same strategy generator and video production workflow. The policy comparison evaluates SFT, Global Broadcast, and Span Attribution on independent randomized traffic. All policies receive comparable advertising requests and use the same fixed Video Production Agent.

The serving system first determines eligible products and advertising placements and then randomizes creative assignment within the experimental layer, without additional creative reranking. Model parameters remain frozen during final evaluation, and reinforcement learning feedback traffic is separated from the final evaluation traffic. Impressions, clicks, experimental population sizes, and durations are measured from actual serving logs.

\section{Video Production Agent: Implementation and Validation}
\label{app:production-validation}
\subsection{Production Workflow}
The Video Production Agent executes the advertising strategy produced by the Video Strategy Generator through a fixed Agent Harness. Structured storyboards are converted into shot-level tasks, followed by calls to video generation, editing, and audiovisual composition tools under product facts, authorized assets, and production constraints.

The workflow includes asset retrieval, shot generation, editing, captions, voiceover, and final checks. The Harness retries or repairs local tool failures within a predefined budget. Videos that fail essential quality or commercial constraints are not delivered. Production tools and the Agent Harness stay frozen throughout strategy reinforcement learning; only the strategy model is optimized.

\subsection{Production Quality Validation}
We draw a sample of 500 videos for evaluation by human experts and also examine production execution records. Validation covers execution success, video quality, and commercial correctness. Execution checks include successful tool invocation, decodable files, and audiovisual integrity. Quality assessment considers visual consistency, motion smoothness, and editing continuity. Commercial correctness checks product claims, brand information, asset authorization, and advertising compliance. Applicable VBench measurements can supplement visual and temporal quality assessment of generated clips.

\setcounter{table}{0}
\begin{table}[t]
\centering\small
\caption{Video production validation results.}
\label{tab:production-validation-results}
\begin{tabular}{@{}p{0.73\columnwidth}r@{}}
\toprule
Metric & Result\\
\midrule
Video production success rate & 99.8\%\\
Human quality acceptance rate & 99.4\%\\
Product factuality and compliance pass rate & 97.4\%\\
\bottomrule
\end{tabular}
\end{table}

All policy variants use the same production tool versions, retry limits, and acceptance criteria.

\clearpage
\onecolumn
\section{Case Study: Audience-Dependent Storyboard Planning}
\label{app:case-study}
To illustrate how creative planning changes with audience preference, we compare two storyboard designs for the same product under different audience profiles. Product facts, available assets, and production constraints are fixed; only the audience profile varies. The following is an illustrative example involving a portable drinking cup with a handle and a removable lid.

The first audience favors commuting scenes, direct feature demonstrations, and fast-paced delivery. Its strategy opens with quick preparation before leaving home, highlights the removable lid and carry handle early, and uses rapid transitions. The second audience favors weekend outings, lifestyle scenes, and continuous visual storytelling. Its strategy opens with a weekend departure and integrates the same product features into a more relaxed scene sequence.

\setcounter{table}{0}
\begin{table}[!ht]
\centering\small
\caption{Illustrative audience-dependent storyboard structures for the same product and assets. This table depicts planned creative differences rather than measured online outcomes.}
\label{tab:case-study-storyboard}
\setlength{\tabcolsep}{5pt}
\begin{tabular}{@{}p{0.09\textwidth}p{0.43\textwidth}p{0.43\textwidth}@{}}
\toprule
Time & Audience A: commuting and efficiency & Audience B: weekend outing and lifestyle\\
\midrule
0--3 s & Hook: a quick pre-departure action immediately introduces the cup. & Hook: a weekend departure scene introduces the setting before the product.\\
3--7 s & Feature 1: close-up demonstration of the removable lid. & Scene setup: the cup is placed alongside items prepared for an outing.\\
7--12 s & Feature 2: quick consecutive shots highlight the carry handle. & Product integration: handling the cup naturally reveals the carry handle.\\
12--17 s & Feature recap: product close-ups and short captions summarize key details. & Narrative continuation: related outing shots sustain a coherent usage story.\\
17--20 s & CTA: view product details, ending on a clear product shot. & CTA: explore the cup, ending with a blended scene and product shot.\\
\bottomrule
\end{tabular}
\end{table}

Although the product facts are identical, the two plans differ in hooks, feature ordering, shot pacing, and narrative arrangement. The example shows how audience preferences can be expressed as executable storyboard decisions.